\documentclass[aps, prx, twocolumn, superscriptaddress, amsmath, amssymb]{revtex4-2}
\usepackage{graphicx}
\usepackage[colorlinks, linkcolor=blue, citecolor=blue, urlcolor=blue]{hyperref}
\usepackage{braket}
\usepackage{physics}

\newcommand{\nn}{\nonumber \\} 

\newcommand{\dg}{^{\dagger}}

\newcommand{\half}{\frac{1}{2}}

\begin{document}

\title{Microwave characterization of interdot couplings and relaxation rates in a minimal Kitaev chain}

\author{Jiajun Xu}
\affiliation{Tsung-Dao Lee Institute, Shanghai Jiao Tong University, Shanghai 201210, China}

\author{Yutong Chen}
\affiliation{Tsung-Dao Lee Institute, Shanghai Jiao Tong University, Shanghai 201210, China}

\author{Chun-Xiao Liu}
\email{Corresponding author: chunxiaoliu62@sjtu.edu.cn}
\affiliation{Tsung-Dao Lee Institute, Shanghai Jiao Tong University, Shanghai 201210, China}
\affiliation{School of Physics and Astronomy, Shanghai Jiao Tong University, Shanghai 200240, China}
\affiliation{State Key Laboratory of Micro and Nano Engineering Science, Shanghai Jiao Tong University, Shanghai 201210, China}
\affiliation{School of Quantum Science and Technology, Shanghai Jiao Tong University, Shanghai 201210, China}

\date{\today}

\begin{abstract}
Interaction between external time-dependent fields and nanoscale quantum confinement gives rise to many novel phenoemena in electronic transport.
In the current work, we theoretically investigate photon-assisted tunneling in a minimal Kitaev chain driven by an ac gate voltage. Interestingly, current resonances associated with single-electron transfer and Cooper-pair splitting coexist in a charge stability diagram, enabling independent extraction of elastic cotunneling and crossed Andreev reflection amplitudes. 
These resonances provide a new spectroscopic method to calibrate the coupling balance required for a Majorana sweet spot. We further propose a protocol to measure relaxation rate within each parity subspace.
Together, these capabilities establish photon-assisted tunneling as a powerful tool for characterizing Kitaev chains and open up a new pathway for manipulating Majorana devices using microwave.
\end{abstract}

\maketitle

\textit{Introduction.---}Microwave irradiation can open pathways for electronic transport that are otherwise energetically forbidden~\cite{Tien1963Multiphoton}. 
For photon-assisted tunneling in few-electron nanostructures, electrons exchange discrete energy quanta with ac electric fields, enabling transitions between states of different energies~\cite{Wiel2002Electron, Platero2004Photon, Kohler2005Driven}. 
Such an interplay between photons and charges gives rise to driven quantum dynamics, including spatial Rabi oscillations and Floquet transport, and provides a versatile tool for probing and controlling quantum devices~\cite{Kouwenhoven1994Photon, Stafford1996Resonant, Stoof1996Time}. 
Ranging from single-electron transistors to coupled quantum dots and charge qubits, microwave spectroscopy reveals characteristic energy scales, such as charging energies, interdot tunnel couplings and relaxation rates, and furthermore resonant driving enables coherent manipulation of electronic states~\cite{Kouwenhoven1994Observation,Oosterkamp1997Photon, Oosterkamp1998Microwave, Hayashi2003Coherent, Petta2004Manipulation,Petersson2010Quantum, vanZanten2020Photon}.

A quantum dot-superconductor array offers a versatile platform for engineering quantum devices, e.g., Cooper pair splitters~\cite{Beckmann2004Evidence,Hofstetter2009Cooper,Das2012High,Tan2015Cooper, Wang2022Singlet,Wang2023Triplet}, Andreev spin qubits~\cite{Zazunov2003Andreev,Chtchelkatchev2003Andreev,Wendin2007Quantum,Padurariu2010Theoretical,Park2017Andreev,PitaVidal2023Direct}, and topological Kitaev chains~\cite{Sau2012Realizing,Leijnse2012Parity}.
In particular, Majorana zero modes in Kitaev chains are exotic non-Abelian anyons and have been regarded as the building blocks of topological quantum computing~\cite{Kitaev2001Unpaired, Nayak2008Non-Abelian, Alicea2012New, DasSarma2015Majorana}. 
Recently, much experimental effort has been made on realizing few-site Kitaev chains, and on manipulating Majorana-based parity qubits~\cite{Dvir2023Realization, tenHaaf2024Twosite,Bordin2024Crossed,Bordin2023Tunable, Zatelli2024Robust,Bordin2025Enhanced, tenHaaf2025Observation,Bordin2026Probing, tenHaaf2026Probing, Huisman2026Using,Zhang2026Gate, vanLoo2026Single, Zatelli2026Majorana}.
In order to reach the optimal operating regime of these devices, it is important to fine-tune the interdot tunneling amplitudes to the balance point and to determine their magnitudes~\cite{Liu2022Tunable, Tsintzis2022Creating,Liu2024Enhancing,Liu2024Coupling,Luethi2024From}.
Currently, the primary method is to measure dc conductance spectroscopy in the charge stability diagram, of which the precision of determining the sweet-spot conductance peak is often obscured by thermal broadening~\cite{Dvir2023Realization, tenHaaf2024Twosite, Zatelli2024Robust, Bordin2025Enhanced, tenHaaf2025Observation}.
On the other hand, as experimental efforts are shifting toward time-domain manipulation of Majorana zero modes, a more detailed understanding and characterization of the system’s dynamical properties, e.g., relaxation rate, will become increasingly valuable for interpreting the outcomes of parity readout, Rabi and Ramsey oscillations, and for designing future experiments to demonstrate the non-Abelian exchange statistics of Majorana zero modes~\cite{Liu2023Fusion,Tsintzis2024Majorana, Pan2025Rabi,Miles2026Braiding, Pan2026Scaling, Miles2026Revealing}.


In this Letter, we theoretically investigate photon-assisted tunneling in a minimal Kitaev chain. We show that current resonances associated with single-electron transfer and Cooper-pair splitting coexist in a charge-stability diagram, enabling independent extraction of the strengths of $t_K$ and $\Delta_K$ with a high precision. 
This spectroscopic method thus provides a new route to identifying the Majorana sweet spot. 
In addition, photon-assisted tunneling enables excitation within each parity sector. 
Building on this, we propose a protocol to separately measure relaxation rates within the even- and odd-parity sectors, providing access to the relaxation dynamics of the Kitaev chain.
Our theory will provide guidance to new experiments of microwave spectroscopy for Kitaev chain devices, and open up a new pathway for manipulating Majorana modes above the ground-state manifold.

\begin{figure}[tbp]
\centering
\includegraphics[width=\linewidth]{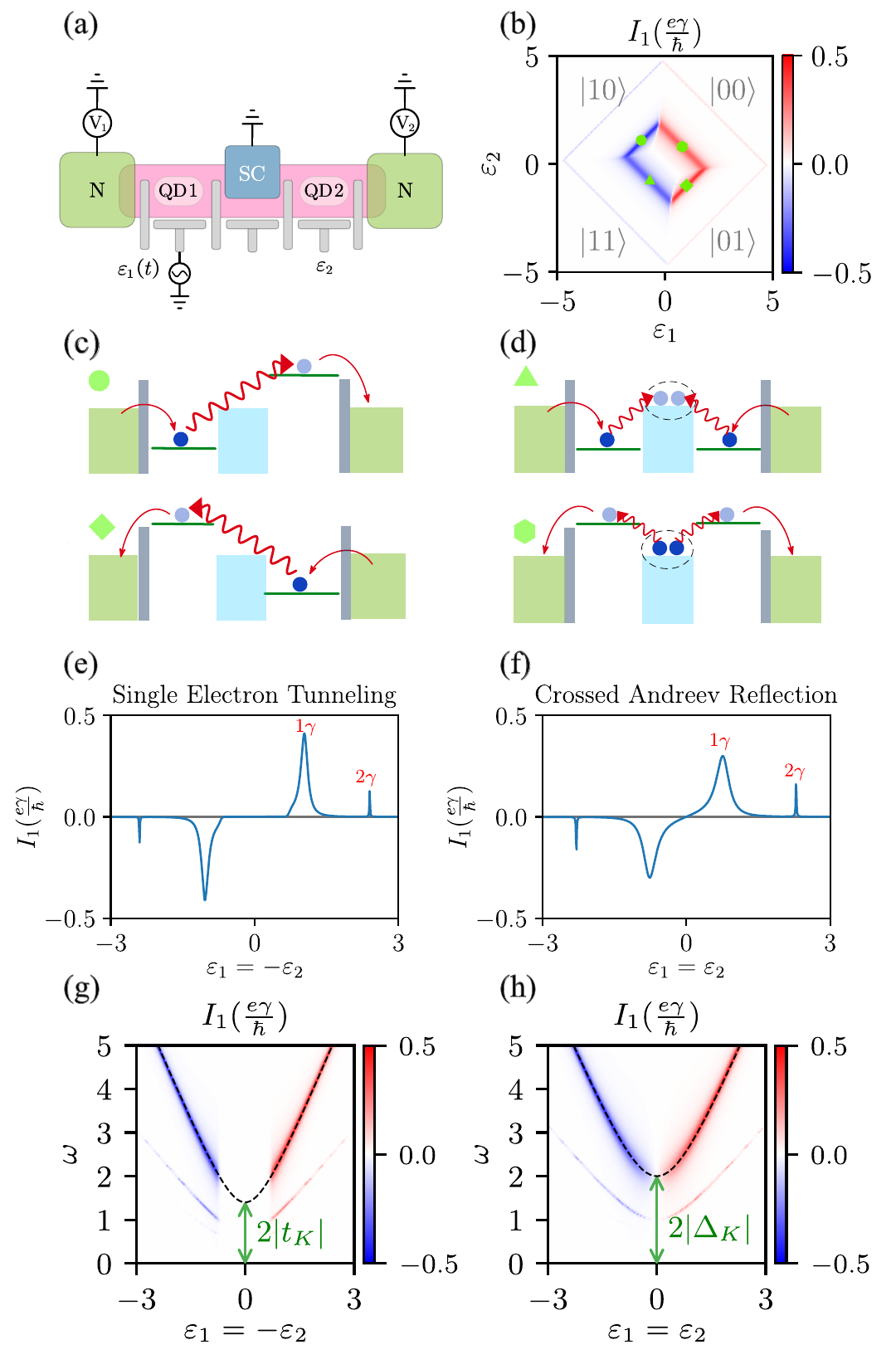}
\caption{(a) Schematic of the three-terminal junction including a Kitaev chain. An ac voltage is applied to the gate of dot 1.
(b) Analytical photon-assisted current $I_1$ in the $(\varepsilon_1,\varepsilon_2)$ plane.
(c),(d) Schematic illustrations of photon-assisted single-electron transfer, and Cooper pair splitting or combination.
(e),(f) Current cutlines along $\varepsilon_1=-\varepsilon_2$ and $\varepsilon_1=\varepsilon_2$, respectively, showing dominant single-photon resonances and weaker multiphoton satellite peaks.
(g),(h) Current maps in the energy-frequency plane. Hyperbolic fits to the resonance trajectories allow extraction of $t_K$ and $\Delta_K$.
Parameters for (b), (e), and (f) are $t_K=0.7$, $\Delta_K=1$, $A=0.5$, $\gamma=0.01$, $k_BT=0.015$, and $\omega=2.5$.
}
\label{fig:current}
\end{figure}

\textit{Setup and Hamiltonian.---}We consider a three-terminal junction as shown in Fig.~\ref{fig:current}(a).
A minimal Kitaev chain consists of two normal quantum dots connected by a hybrid superconducting segment, with the dots being further coupled to two external normal leads respectively. 
The total Hamiltonian is  
\begin{align}
    & H = H_{K} + H_{ac}(t) + H_{\rm leads}, \nn
    & H_{K}= \varepsilon_1 n_1 + \varepsilon_2 n_2+ t_K c\dg_2 c_1 + \Delta_K c_2 c_1 + H.c., \nn
    & H_{ac}(t) = A \cos(\omega t) n_1, \nn
    & H_{\rm leads}=\sum_{i=1,2}\sum_{k} (\varepsilon_{k,i} - \mu_i)f\dg_{k,i}f_{k,i} + t_{c,i} f\dg_{k,i} c_i + H.c.,
    \label{eq:H_tot}
\end{align}
Here, $H_K$ is the Kitaev chain Hamiltonian, $c_i$ is the annihilation operator of a spin polarized orbital in dot $i$, $n_i = c\dg_i c_i$ is the charge occupancy, $\varepsilon_i$ is the on-site energy relative to the superconductor chemical potential, and $t_K$ and $\Delta_K$ are the effective normal and Andreev couplings between quantum dots mediated by subgap states inside the hybrid region.
In the number occupancy representation, $H_K$ can be written as 
\begin{align}
    & H_{K}= H_e \oplus H_o= 
    (\overline{\varepsilon} \sigma_z + \Delta_K \sigma_x) \oplus 
    (\delta \varepsilon \sigma_z + t_K \sigma_x),
    \label{eq:H_K}
\end{align}
which is block diagonal due to fermion parity conservation.
$\sigma_i$ are Pauli matrices acting on $\{\ket{11},\ket{00} \}$ in the even-parity subspace and $\{\ket{10},\ket{01} \}$ in the odd one, $\overline{\varepsilon} = (\varepsilon_1 + \varepsilon_2)/2$, $\delta\varepsilon = (\varepsilon_1 - \varepsilon_2)/2$, and an unimportant global energy shift is neglected.
In addition, a periodic drive $H_{ac}(t)$ is applied on dot 1, with an amplitude $A$ and frequency $\omega$.
$H_{\rm leads}$ denotes the reservoirs of electrons $f_{k,i}$ with chemical potential $\mu_i$, and single electron tunneling between quantum dots and normal leads with a strength $t_{c,i}$.

\textit{Photon-assisted transport.---}The dynamics of the system is governed by the Lindblad master equation
\begin{align}
    \dot{\rho}_{ab}  &= -i [H_K + H_{ac}(t), \rho]_{ab} + D_{ab} \nn
    D_{ab} &= \begin{cases}
\sum_{k \neq a} \Gamma_{a k} \rho_{kk} - \sum_{k \neq a} \Gamma_{ka} \rho_{aa}   \quad (a = b) \\
-\frac{1}{2} \left( \sum_{k \neq a} \Gamma_{ka} + \sum_{k \neq b} \Gamma_{kb} \right) \rho_{ab}  \quad (a \neq b),
    \end{cases}
    \label{eq:Lindblad_eq}
\end{align}
where $\rho$ is a $4 \times 4$ reduced density matrix of the Kitaev chain.
Here, we choose the eigenstates of $H_K$ in Eq.~\eqref{eq:H_K} as our basis.
Thus $H_K = \text{diag}(-E_e, E_e, -E_o, E_o)$ becomes diagonal, with $E_e = \sqrt{\overline{\varepsilon}^2 + \Delta^2_K}$ and $E_o = \sqrt{(\delta \varepsilon)^2 + t^2_K}$.
$D_{ab}$ describes the irreversible dynamics induced by the normal leads.
$\Gamma_{ab} = \sum_{i=1,2}\left( \Gamma^+_{i,ab} + \Gamma^-_{i, ab} \right)$ are transition rates from state $b$ to $a$ due to single electron tunneling with the normal leads.
They are obtained using Fermi's golden rule with $\Gamma^+_{i,ab} = \gamma_{i} \abs{\bra{a}c\dg_i \ket{b}}^2n_F(E_b-E_a-eV_i)$ and $ \Gamma^-_{i,ab} = \gamma_{i} \abs{\bra{a}c_i \ket{b}}^2[1- n_F(E_a-E_b-eV_i)]$.
Here $\gamma_{i} = 2\pi t^2_{c,i} D $ is the lead tunnel rate with $D$ being the lead density of states, $n_F$ is the Fermi distribution at temperature $k_BT$, and $V_i$ is the chemical potential of lead $i$.
In this work, we only focus on the pump configuration by setting $V_1=V_2=0$, because photon-assisted tunneling phenomena are most prominent in this regime.
On the other hand, the driving Hamiltonian now becomes 
\begin{align}
    &H_{ac}(t) = H_{ac,e}(t) \oplus H_{ac,o}(t) \nn
    &= -\half A\cos(\omega t) [\left( q_e \sigma_z + p_e \sigma_x \right) \oplus \left( q_o \sigma_z + p_o \sigma_x \right)],
    \label{eq:H_ac}
\end{align}
where $q_e = \overline{\varepsilon}/E_e, p_e = \Delta_K/E_e, q_o = \delta \varepsilon/E_o, p_o = t_K/E_o$.
In order to eliminate the explicit time dependence in Eq.~\eqref{eq:H_ac}, we perform two successive unitary transformations.
For illustration, we only work in the even-parity subspace, and the results for the odd-parity one follow by replacing the subscript $e$ with $o$.
The first unitary transformation is $U_1(t) = \exp \{ i\phi(t) \sigma_z\}$ with $\phi(t) = Aq_e \sin(\omega t)/2\omega$, yielding 
\begin{align}
    H'_{ac,e}(t)&=U\dg_1 H_{ac,e}(t) U_1 -i U\dg_1 \dot{U}_1 \nn
    &= -\half A \cos(\omega t) p_e  e^{-2i\phi(t) }\sigma_+ + H.c. \nn
    &= \sum_n \frac{np_e\omega}{q_e} J_n\left( \frac{Aq_e}{\omega}\right) e^{-in\omega t} \sigma_+ + H.c.
\end{align}
where $\sigma_+ = (\sigma_x + i \sigma_y)/2$, and $J_n(z)$ is the $n$-th order Bessel's function.
Here we have used the Jacobi-Anger expansion $e^{iz\sin(\omega t)} = \sum_{n=-\infty}^{+\infty} J_n(z)e^{in\omega t}$ as well as the identity $J_{n-1}(z) + J_{n+1}(z) = 2nJ_{n}(z)/z$.
Then we perform a second transformation using $U_2(t)=e^{iN\omega t\sigma_z/2}$, and drop the rapidly oscillating terms under the rotating-wave approximation.
In this rotating frame, the original $H_K + H_{ac}(t)$ becomes time independent as below 
\begin{align}
    H_{\text{eff},N} &= [(E_e - N\omega/2)\sigma_z + B_{e,N} \sigma_x] \nn
    & \oplus [(E_o - N\omega/2)\sigma_z + B_{o,N} \sigma_x],
    \label{eq:H_eff}
\end{align}
where $B_{e,n} = \frac{np_e\omega}{q_e} J_n( \frac{Aq_e}{\omega})$.
Equation~\eqref{eq:H_eff} describes the slow dynamics near the $N$-photon resonances.
Now the Lindblad master equation is simplified to 
$\dot{\rho}_{ab}  = -i [H_{\text{eff},N}, \rho]_{ab} + D_{ab}$, where the forms of $D_{ab}$ are not changed compared to Eq.~\eqref{eq:Lindblad_eq}, because both $U_{1}(t)$ and $U_{2}(t)$ are diagonal.
For simplicity but without loss of generality, we assume symmetric lead couplings $\gamma_1=\gamma_2=\gamma$.
Under these assumptions, a stationary state solution ($\dot{\rho}=0$) has an ansatz of $\rho =\begin{pmatrix} P_{-E_{e}} & \chi_e \\ \chi^*_e & P_{E_{e}}  \end{pmatrix} \oplus \begin{pmatrix} P_{-E_{o}} & \chi_o \\ \chi^*_o & P_{E_{o}}  \end{pmatrix}$ where $P_{\alpha}$ are the populations of four quantum states $\ket{\pm E_{e/o}}$.
Here a finite coherence $\chi_{e/o}$ arises from the competition between coherent ac driving and the decoherence induced by the normal leads.
Plugging it into the Lindblad master equation and using the current formula of $ I_1 = -e\sum_{a,b}(\Gamma^+_{1, ab} -\Gamma^-_{1, ab} )P_{b}$, we eventually obtain the following photon-assisted current 
\begin{align}
    & I_1 = \sum_N e \gamma \left[ w_e \frac{  C_{e,N}}{ 1 + \left( \frac{2E_e - N \omega}{2\gamma} \right)^2}  +w_o \frac{   C_{o,N}}{ 1 + \left( \frac{2E_o - N \omega}{2\gamma} \right)^2} \right],
    \label{eq:I_PAT}
\end{align}
where $C_{\alpha, N} =  \frac{p^2_{\alpha} N^2 \omega^2 J^2_N(\frac{Aq_{\alpha}}{\omega})}{q_{\alpha}\gamma^2} $ with $\alpha =e,o$, and $w_e = 1 - w_o= n_F(E_o - E_e)$, which is generally either 0 or 1, denoting the ground-state parity.
Equation~\eqref{eq:I_PAT} is the first central result of our work.
We note that in the limit of weak lead coupling $\gamma \ll \omega$, transport processes pertaining different numbers of photons are almost mutually independent and thus the total current is a direct sum of them.
In particular, the condition for the occurrence of the  $N$-photon satellite peak is 
\begin{align}
    N\omega = 2 E_{e/o}, \quad N=1,2,3...,
    \label{eq:resonance}
\end{align}
where the energy of $N$ photons matches the gap between the ground and excited states within the same parity sector.

Figure~\ref{fig:current}(b) shows the color map of a representative photon-assisted current given by Eq.~\eqref{eq:I_PAT}.
The resonance lines in the upper-left and lower-right quadrants arise from photon-assisted single-electron transfer between the dots.
As illustrated in Fig.~\ref{fig:current}(c), an electron from the left lead first enters dot 1, absorbs microwave photons to reach the higher-energy orbital in dot 2, and then exits into the right lead.
The transport direction is reversed when the relative ordering of the dot energies is reversed.
For $t_K\ll\omega$, the resonance condition further reduces to a more intuitive form of $|\varepsilon_1-\varepsilon_2|\approx N\omega$, corresponding to absorption of $N$ photons to bridge the dot energy detuning.
Figure~\ref{fig:current}(e) shows a current cut along $\varepsilon_2=-\varepsilon_1$, where the weaker satellite peaks are associated with two-photon absorptions.
Their amplitudes are governed by the Bessel-function factor $J_N^2(Aq_o/\omega)$ and decrease rapidly with $N$ for the parameters shown.
This photon-assisted transport via single-electron tunneling is analogous to that in a conventional semiconductor double quantum dots~\cite{Oosterkamp1998Microwave, Hayashi2003Coherent, Petta2004Manipulation,Petersson2010Quantum,Kouwenhoven1994Photon, Stafford1996Resonant, Stoof1996Time}.

By contrast, a novel phenomenon in the Kitaev chain device is the additional resonances appearing in the upper-right and lower-left quadrants, where transport involves the transfer of Cooper pairs between the dots and the superconducting condensate, as illustrated in Fig.~\ref{fig:current}(d).
For $\varepsilon_{1,2}<0$, each dot is first loaded with an electron from its adjacent lead.
Photon absorption then enables the two electrons to combine into a Cooper pair and flow into the condensate, leaving both dots empty and allowing the cycle to repeat.
For $\varepsilon_{1,2}>0$, photon absorption instead drives the splitting of a Cooper pair from the condensate into one electron on each dot; the electrons subsequently escape into the adjacent leads.
For $\Delta_K\ll\omega$, the resonance condition can be approximated as $|\varepsilon_1+\varepsilon_2|\approx N\omega$, reflecting the energy required to transfer a Cooper pair between the dots and the condensate.
These resonances are resolved more clearly in the current cut along $\varepsilon_1=\varepsilon_2$ shown in Fig.~\ref{fig:current}(f).
We call this new phenomenon \textit{photon-assisted crossed Andreev reflection}, which constitutes another main finding of this work.

\begin{figure*}[tbp]
\centering
\includegraphics[width=0.7\linewidth]{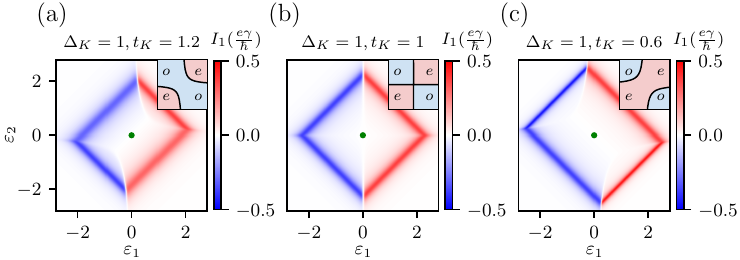}
\caption{\textbf{Microwave spectroscopy of a minimal Kitaev chain.} Left-lead current $I_1$ in the $(\varepsilon_1, \varepsilon_2)$ plane for $\Delta_K<t_K$, $\Delta_K=t_K$, and $\Delta_K>t_K$ (left to right). 
The current resonances form a tilted rectangle contour whose geometry reflects the relative strengths of hopping and pairing. 
At $t_K=\Delta_K$, the pattern becomes a tilted square and symmetric about the origin marked as a green dot.
Here parameters are chosen to be: $A=0.5,\gamma=0.01,k_BT=0.015$, $\Delta_K=1$. 
From left to right, $t_K=1.2, 1.0$, and $0.6$, respectively.
The insets show the corresponding charge stability diagrams defined by $E_o-E_e$}
\label{fig:sweet_spot}
\end{figure*}

\textit{Coupling strengths and sweet spot.---}We now consider useful applications of the photon-assisted transport to device characterization.
We notice that the peak trajectories in Eq.~\eqref{eq:resonance} form hyperbola in the energy-frequency plane as below
\begin{align}
    t^2_K = \left( \frac{N\omega}{2}\right)^2 - (\delta \varepsilon)^2, \quad \Delta^2_K = \left( \frac{N\omega}{2}\right)^2 - \overline{\varepsilon}^2.
    \label{eq:hyperbola}
\end{align}
Here, the distance between the vertex of the hyperbola and $\omega=0$ axis is equal to twice the coupling strength.
Figure~\ref{fig:current}(g) focuses on the single-electron transfer scenario, showing photon-assisted current in the $(\delta \varepsilon, \omega)$ plane.
A fitting of the positions from single-photon peaks with a hyperbola function gives $t^{\rm fit}_K=0.70002$, close to the actual value of $t_K=0.7$ used in the model calculation.
Similarly, in Fig.~\ref{fig:current}(h), the extracted value of $\Delta^{\rm fit}_K=1.00006$, in excellent agreement with the input value $\Delta_K=1$.
Therefore, microwave spectroscopy provides a new and useful method for extracting two important parameters of $t_K$ and $\Delta_K$ in a Kitaev chain.

Furthermore, we propose a new way of finding the sweet spot, based on the fact that currents due to single electron tunneling and crossed Andreev reflection can emerge simultaneously in the charge stability diagram, see Fig.~\ref{fig:current}(b).
The idea is to examine the current pattern at a fixed frequency $\omega$ in the $(\varepsilon_1, \varepsilon_2)$ plane.
Based on Eq.~\eqref{eq:hyperbola}, the distance between the resonance lines and the origin $(\varepsilon_1, \varepsilon_2)=(0,0)$ has a sensitive dependence on $t_K$ and $\Delta_K$.
As shown in Fig.~\ref{fig:sweet_spot}, as the relative strength of $t_K$ and $\Delta_K$ is varied, the current peak contour goes from a tilted rectangle, to a square diamond, and then to a tilted rectangle again but in the opposite direction.
In particular, a square diamond shape indicates the sweet spot with balanced couplings of $t_K = \Delta_K$, see Fig.~\ref{fig:sweet_spot}(b).

\begin{figure}[tbp]
\centering
\includegraphics[width=1\linewidth]{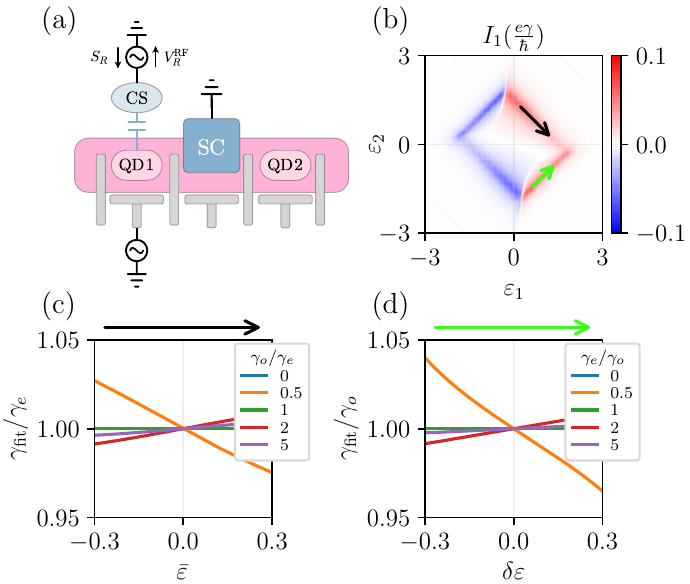}
\caption{\textbf{Relaxation-rate extraction in a minimal Kitaev chain.} (a) Device schematic. An additional charge sensing dot is used to detect charge on dot 1. (b) Left-lead photon-assisted current $I_1$ in the $(\varepsilon_1, \varepsilon_2)$ plane. (c), (d) $\gamma_{\mathrm{fit}}/\gamma_e$ and $\gamma_{\mathrm{fit}}/\gamma_o$ extracted from single-exponential fits to the local charge decay along the arrows indicated in panel (b). 
For all rate ratios shown, the fitted rate recovers the corresponding parity-sector relaxation rate at high-symmetry points.
Model parameters: $t_K=0.7,\Delta_K=1,A=0.5,\omega=2.5,\gamma=0.01,k_BT=0.015,\gamma_e=0.08,\gamma_o=0.06$.  }
\label{fig:relaxation}
\end{figure}

\textit{Parity-dependent relaxation rate.---}Relaxation between quantum states is another crucial property of a quantum device.
In a charge qubit, the relaxation rate can be extracted using an additional charge sensor nearby~\cite{Petta2004Manipulation}, because relaxation takes place only between bonding and anti-bonding states with a single electron.
We now generalize this method to a minimal Kitaev chain.
When the ac drive is turned off and the normal leads are removed, the decay rate of $\expval{n_1(t)}$ in general is a complicated combination of both relaxation rates $\gamma_e$ and $\gamma_o$,
\begin{equation}
    \langle n_1(t)\rangle
    = n_{1,\text{a}}
    + A_e e^{-\gamma_e t}
    + A_o e^{-\gamma_o t},
    \label{eq:local-charge-relaxation}
\end{equation}
where $n_{1,\text{a}}$ is the asymptotic occupancy number after long time, and $A_\alpha = P_{E_\alpha}(0)
    [\langle E_\alpha|\hat n_1|E_\alpha\rangle
        - \langle -E_\alpha|\hat n_1|-E_\alpha\rangle]$
has a sensitive dependence on the initial population of the excited states.
Relative to the double quantum dots, now all the four quantum states in both parity subspaces $\ket{\pm E_{e/o}}$ contribute to the system dynamics, leading to a complicated combination of two distinct decay modes in the sensed charge, see Eq.~\eqref{eq:local-charge-relaxation}.
However, we notice that the situation is greatly simplified at highly symmetric point.
For example, when $\varepsilon_1 = \varepsilon_2$ and $\langle  E_{o}| n_1 |E_{o} \rangle = \langle - E_{o}| n_1 | -E_{o} \rangle$, $A_o=0$ and the odd-parity contributions vanishes completely, yielding
\begin{align}
    \expval{n_1(t)} = n_{1,\text{a}} + A_e e^{-\gamma_e t}
\end{align} 
where now $n_{1,\text{a}}=u^2_e[P_{E_e}(0) + P_{-E_e}(0)] + [P_{E_o}(0) + P_{-E_o}(0)]/2$ and $A_e =P_{E_e}(0) q^2_e $.
Similarly, for resonance peaks associated with single electron tunneling, the point with $\varepsilon_1 = - \varepsilon_2$ would give $\gamma_{o}$ without the influence from the even-parity states.
As shown in Figs.~\ref{fig:relaxation}(c) and~\ref{fig:relaxation}(d), the extracted decay rate $\gamma_{\text{fit}}$ gives a very faithful indication of the intrinsic parity-dependent relaxation rates at highly symmetric point ( $\overline{\varepsilon}=0$ or $\delta\varepsilon=0$), which does not rely on the initial conditions as well as the ratios $\gamma_{o}/\gamma_{e}$.

\textit{Discussion.---}Photon-assisted transport in a minimal Kitaev chain manifests intriguing features that have not been observed in a conventional double quantum dots.
For example, energy quanta from ac fields can facilitate either splitting or recombination of Cooper pairs, which we call \textit{photon-assisted crossed Andreev reflection}.
In addition, satellite current peaks due to single electron transfer and Cooper pair splitting now appear in distinct regions in the charge stability diagram, with a distance much greater than both lead coupling and finite temperature.
Thus it can circumvent the problem of peak broadening and provides a possibly more precise way of determining $t_K$, $\Delta_K$ and Majorana sweet spot.
We emphasize that our proposed setup is already implemented in the state-of-the-art Kitaev chain devices~\cite{Dvir2023Realization, tenHaaf2024Twosite,Bordin2024Crossed,Bordin2023Tunable, Zatelli2024Robust, Zhang2026Gate}, and that the only new ingredient to be added is an ac drive of frequency $f \sim 2\Delta_K/h \sim 20$ GHz applied on the dot gate voltage.
The protocol for measuring parity-dependent relaxation rate is also very feasible, requiring a setup containing an additional charge sensor similar to Ref.~\cite{vanLoo2026Single, Zatelli2026Majorana} in a hybrid nanowire or in a 2DEG platform.
Our work combines microwave dynamics with Kitaev chain devices, allowing for coherent transitions between the ground and excited states.
We thus expect our work will motivate new and interesting directions  in this field, e.g., dynamical characterization of an extended Kitaev chain~\cite{Bordin2025Enhanced, tenHaaf2025Observation,Bordin2026Probing, tenHaaf2026Probing, Huisman2026Using}, as well as manipulation of Majorana zero modes above the ground-state manifold~\cite{Kornich2021Braiding}.

\textit{Summary.---}
To summarize, we theoretically studied photon-assisted tunneling phenomena in a minimal Kitaev chain.
We proposed how to extract coupling strengths, to find Majorana sweet spots, and to extract parity-dependent relaxation rates.
Our work opens a new avenue for investigating Kitaev chains through microwave-driven transitions.

\begin{acknowledgments}
We are grateful to Alberto Bordin, Yuli Nazarov and Leo P. Kouwenhoven for inspiring discussions.
This work was supported by the National Natural Science Foundation of China No. 12674617, by startup funds from Shanghai Jiao Tong University.
\end{acknowledgments}



\bibliography{references_CXL.bib}

\appendix
\onecolumngrid
\vspace{1cm}
\begin{center}
{\bf\large Supplemental Materials for ``Microwave characterization of interdot couplings and relaxation rates in a minimal Kitaev chain''}
\end{center}
\vspace{0.5cm}

\setcounter{secnumdepth}{3}
\setcounter{equation}{0}
\setcounter{figure}{0}
\renewcommand{\theequation}{S-\arabic{equation}}
\renewcommand{\thefigure}{S-\arabic{figure}}
\renewcommand\figurename{Supplementary Figure}
\renewcommand\tablename{Supplementary Table}
\newcommand\Scite[1]{[S\citealp{#1}]}
\newcommand\Scit[1]{S\citealp{#1}}
\makeatletter \renewcommand\@biblabel[1]{[S#1]} \makeatother


\section{Symmetric Solution to Lindblad Equation}

\label{app:stationary_current}

We solve the Lindblad equation~\eqref{eq:Lindblad_eq} in the
$N$-photon rotating frame defined by Eq.~\eqref{eq:H_eff}.
The two frame transformations are diagonal in the eigenbasis of
$H_K$, so the dissipator retains the form given in the main text.
We consider zero bias, equal lead temperatures, and symmetric
tunnel couplings $\gamma_1=\gamma_2=\gamma$.

At zero bias, electron addition and removal for a transition from
$\lvert b\rangle$ to $\lvert a\rangle$ carry the same Fermi factor
$n_F(E_a-E_b)$. For a pair of opposite-parity eigenstates, the
squared matrix elements for addition and removal, summed over both
dots, add to unity. Hence
\begin{equation}
    \Gamma_{ab}=\gamma n_F(E_a-E_b)
    \qquad \text{for opposite-parity states}.
    \label{eq:app_symmetric_lead_rate}
\end{equation}
The lead-induced rates between states of the same parity vanish.

For either parity sector, the outgoing rates from
$\lvert -E_\alpha\rangle$ and $\lvert E_\alpha\rangle$ sum to
$2\gamma$ by $n_F(x)+n_F(-x)=1$. The off-diagonal dissipator thus
gives $D_{-E_\alpha,E_\alpha}=-\gamma\chi_\alpha$. Writing
$\delta_{\alpha,N}=2E_\alpha-N\omega$, we obtain the stationary
coherence from
\begin{align}
    0 &=
    (i\delta_{\alpha,N}-\gamma)\chi_\alpha
    +iB_{\alpha,N}(P_{-E_\alpha}-P_{E_\alpha}),
    \notag\\
    \chi_\alpha &=
    \frac{iB_{\alpha,N}(P_{-E_\alpha}-P_{E_\alpha})}
    {\gamma-i\delta_{\alpha,N}}.
    \label{eq:app_stationary_coherence}
\end{align}
Substituting this solution into the diagonal equations gives the
drive-induced population transfer
\begin{align}
    \left.\dot P_{E_\alpha}\right|_{\mathrm{drive}}
    &=
    -\left.\dot P_{-E_\alpha}\right|_{\mathrm{drive}}
    =
    W_{\alpha,N}(P_{-E_\alpha}-P_{E_\alpha}),
    \notag\\
    W_{\alpha,N}
    &=
    \frac{2|B_{\alpha,N}|^2\gamma}
    {\gamma^2+\delta_{\alpha,N}^2}.
    \label{eq:app_pat_rate}
\end{align}

To solve for the population differences entering the current, we
subtract the diagonal Lindblad equation for $\lvert E_\alpha\rangle$
from that for $\lvert -E_\alpha\rangle$. For the even sector, the
lead contribution is
\begin{align}
    &D_{-E_e,-E_e}-D_{E_e,E_e}
    =\gamma\big[(1-f_d-f_s)(P_{-E_o}+P_{E_o})-(f_d+f_s)P_{-E_e}
        +(2-f_d-f_s)P_{E_e}\big],
    \label{eq:app_even_population_difference}
\end{align}
where $f_d=n_F(E_e-E_o)$ and $f_s=n_F(E_e+E_o)$.
Using $\operatorname{Tr}\rho=1$, the right-hand side reduces to
$\gamma[1-f_d-f_s-(P_{-E_e}-P_{E_e})]$.
Interchanging $e$ and $o$ replaces $f_d$ by $1-f_d$ and leaves
$f_s$ unchanged. Combining the lead and drive terms yields
\begin{align}
    P_{-E_e}^{\mathrm{ss}}-P_{E_e}^{\mathrm{ss}}
    &=
    \frac{\gamma(1-f_d-f_s)}{\gamma+2W_{e,N}},
    \notag\\
    P_{-E_o}^{\mathrm{ss}}-P_{E_o}^{\mathrm{ss}}
    &=
    \frac{\gamma(f_d-f_s)}{\gamma+2W_{o,N}}.
    \label{eq:app_stationary_population_differences}
\end{align}

To evaluate the left-lead current
$I_1=-e\sum_{a,b}(\Gamma^+_{1,ab}-\Gamma^-_{1,ab})P_b$,
we collect the two outgoing transitions from each initial state.
For example, the coefficient of $P_{-E_e}$ is
\begin{equation}
    -\frac{e\gamma}{2}
    \big[(q_e-q_o)f_d+(q_e+q_o)f_s\big].
\end{equation}
Evaluating the other three coefficients and using
$\operatorname{Tr}\rho=1$ gives
\begin{align}
    I_1=\frac{e\gamma}{2}\big[&
        q_e\{1-f_d-f_s-(P_{-E_e}-P_{E_e})\}+q_o\{f_d-f_s-(P_{-E_o}-P_{E_o})\}
    \big].
    \label{eq:app_current_population_differences}
\end{align}
Inserting Eq.~\eqref{eq:app_stationary_population_differences},
we obtain the stationary current in the $N$-photon rotating frame,
\begin{align}
    I_{1,N}^{\mathrm{ss}}
    = e\gamma\bigg[
        &q_e(1-f_d-f_s)\frac{W_{e,N}}{\gamma+2W_{e,N}}+q_o(f_d-f_s)\frac{W_{o,N}}{\gamma+2W_{o,N}}
    \bigg].
    \label{eq:app_stationary_current}
\end{align}

When $2W_{\alpha,N}\ll\gamma$, the current is linear in
$W_{\alpha,N}$, and the leading contributions from resolved photon
resonances can be summed. At low temperature, $f_s\ll1$, so the
thermal factors reduce to $w_e=1-f_d=n_F(E_o-E_e)$ and
$w_o=f_d=1-w_e$. Using
$C_{\alpha,N}=q_\alpha|B_{\alpha,N}|^2/\gamma^2$, we obtain
\begin{align}
    I_1 \simeq e\gamma\sum^{\infty}_{N=1}\bigg[
        &w_e\frac{2C_{e,N}}
        {1+\left(\dfrac{2E_e-N\omega}{\gamma}\right)^2}
        \notag
        +w_o\frac{2C_{o,N}}
        {1+\left(\dfrac{2E_o-N\omega}{\gamma}\right)^2}
    \bigg].
    \label{eq:app_weak_drive_current}
\end{align}

\section{Parity-resolved charge relaxation}
\label{app:charge_relaxation}

\renewcommand{\theequation}{S-\arabic{equation}}
\setcounter{equation}{8}

The microwave drive and the lead couplings are switched off at
$t=0$ after the driven system reaches a periodic steady state.
The dot energies and interdot couplings are held fixed, so the
Hamiltonian during relaxation is $H_K$. The density matrix at the
switching phase sets the initial condition. We use $\hbar=1$ and
assume a bath temperature low enough that upward transitions
within each parity sector can be neglected.

In the eigenbasis of $H_K$, the subsequent evolution follows
the same matrix-element rule as in the main text,
\begin{align}
    \dot{\rho}_{ab}
    &= -i[H_K,\rho]_{ab}+D_{ab}, \notag\\
    D_{ab}
    &=
    \begin{cases}
        \displaystyle
        \sum_{k\neq a}\Gamma_{ak}\rho_{kk}
        -\sum_{k\neq a}\Gamma_{ka}\rho_{aa},
        & a=b, \\[6pt]
        \displaystyle
        -\frac{1}{2}
        (
            \sum_{k\neq a}\Gamma_{ka}
            +\sum_{k\neq b}\Gamma_{kb}
        )\rho_{ab},
        & a\neq b.
    \end{cases}
\end{align}
Here $\Gamma_{ak}$ denotes the transition rate from state $k$
to state $a$. With the drive and leads switched off, the only
nonzero rates are
$\Gamma_{-E_\alpha,E_\alpha}=\gamma_\alpha$ for
$\alpha=e,o$. These transitions take the excited state to the
ground state within the same parity sector. Consequently, the
total population $P_{-E_\alpha}+P_{E_\alpha}$ of each sector is
conserved.

Writing $\chi_\alpha=\langle -E_\alpha|\rho|E_\alpha\rangle$,
Eq.~(S-9) gives
\begin{align}
    \dot P_{E_\alpha}
    &=-\gamma_\alpha P_{E_\alpha},
    \quad
    \dot P_{-E_\alpha}
    =\gamma_\alpha P_{E_\alpha}, \notag\\
    \dot\chi_\alpha
    &=\left(2iE_\alpha-\frac{\gamma_\alpha}{2}\right)
      \chi_\alpha .
    \label{eq:app_relaxation_components}
\end{align}
The populations and coherences therefore evolve as
\begin{align}
    P_{E_\alpha}(t)
    &=P_{E_\alpha}(0)e^{-\gamma_\alpha t}, \notag\\
    P_{-E_\alpha}(t)
    &=P_{-E_\alpha}(0)
      +P_{E_\alpha}(0)\bigl(1-e^{-\gamma_\alpha t}\bigr),
      \notag\\
    \chi_\alpha(t)
    &=\chi_\alpha(0)e^{(2iE_\alpha-\gamma_\alpha/2)t}.
    \label{eq:app_relaxation_solution}
\end{align}

The dot-1 occupation operator $\hat n_1$ preserves parity.
Evaluating
$\langle n_1(t)\rangle=\operatorname{Tr}[\hat n_1\rho(t)]$
using Eq.~\eqref{eq:app_relaxation_solution} yields
\begin{align}
    \langle n_1(t)\rangle
    = n_{1,\infty}
       +\sum_{\alpha=e,o}A_\alpha e^{-\gamma_\alpha t}+2\sum_{\alpha=e,o}e^{-\gamma_\alpha t/2}
       \operatorname{Re}\!\left[
           \chi_\alpha(0)
           \langle E_\alpha|\hat n_1|-E_\alpha\rangle
           e^{2iE_\alpha t}
       \right],
    \label{eq:app_relaxation_charge_full}
\end{align}
where
\begin{align}
    n_{1,\infty}
    &=\sum_{\alpha=e,o}
      \bigl[P_{-E_\alpha}(0)+P_{E_\alpha}(0)\bigr]
      \langle -E_\alpha|\hat n_1|-E_\alpha\rangle,
      \notag\\
    A_\alpha
    &=P_{E_\alpha}(0)
      \bigl[
          \langle E_\alpha|\hat n_1|E_\alpha\rangle
          -\langle -E_\alpha|\hat n_1|-E_\alpha\rangle
      \bigr].
    \label{eq:app_relaxation_amplitudes}
\end{align}
The oscillatory terms vanish if the prepared state is diagonal
in the eigenbasis of $H_K$. They are also suppressed by a
detector that averages over the oscillation periods while
resolving the population decay, with an averaging time
$\Delta t$ satisfying
$\pi/E_\alpha\ll\Delta t\ll1/\gamma_\alpha$ for the sectors
contributing to the signal. Under either condition,
Eq.~\eqref{eq:app_relaxation_charge_full} reduces to the
double-exponential form used in the main text,
\begin{equation}
    \langle n_1(t)\rangle
    =n_{1,\infty}
      +A_e e^{-\gamma_e t}
      +A_o e^{-\gamma_o t}.
    \label{eq:app_relaxation_charge_population}
\end{equation}

The diagonal charge contrast in
Eq.~\eqref{eq:app_relaxation_amplitudes} is $q_\alpha$, with
$q_e=\bar{\varepsilon}/E_e$ and
$q_o=\delta\varepsilon/E_o$.
At the midpoint of an ECT resonance segment,
$\bar{\varepsilon}=0$, and the two even-parity eigenstates have
the same dot-1 occupation. Thus $A_e=0$, and the local charge
signal decays at $\gamma_o$ when $A_o\neq0$.
At the midpoint of a CAR resonance segment,
$\delta\varepsilon=0$ gives $A_o=0$, so the local charge signal
yields $\gamma_e$ when $A_e\neq0$.

When both dot occupations are measured, one can also form
$\hat M_e=\hat n_1+\hat n_2-\mathbb I$ and
$\hat M_o=\hat n_1-\hat n_2$.
The former vanishes in the odd sector and the latter in the
even sector. After averaging out the coherent terms, their
expectation values obey
\begin{equation}
    M_\alpha(t)
    =M_{\alpha,\infty}
     +2q_\alpha P_{E_\alpha}(0)e^{-\gamma_\alpha t},
    \qquad \alpha=e,o.
    \label{eq:app_relaxation_collective}
\end{equation}
Each observable thus isolates one parity sector wherever its
decay amplitude is finite.

\end{document}